\documentclass[lettersize,journal]{IEEEtran}
\usepackage{latexsym}
\usepackage{graphicx}
\usepackage{amsfonts,amssymb,amsmath}
\usepackage{mathtools, cuted}
\usepackage{hyperref}
\usepackage{amsmath}
\usepackage[T1]{fontenc}
\usepackage{cite}
\usepackage{subcaption}
\usepackage{comment}
\usepackage{xcolor}
\usepackage{amsthm}
\usepackage{multirow}
\usepackage{overpic}
\usepackage{steinmetz}
\usepackage{array}
\usepackage{url}
\usepackage{color}
\usepackage{tikz}
\usetikzlibrary{arrows.meta,positioning,fit,backgrounds,calc}

\usepackage{algorithm}
\usepackage{algorithmic}
\usepackage{units}
\usepackage{mathrsfs}
\usepackage[edges]{forest}
\usetikzlibrary{arrows.meta}

\theoremstyle{plain}

\def\BibTeX{{\rm B\kern-.05em{\sc i\kern-.025em b}\kern-.08em
    T\kern-.1667em\lower.7ex\hbox{E}\kern-.125emX}}
\usepackage{balance}

\begin{document}
\title{Joint Source Channel Coding and Modulation for Channel State Information Feedback in 6G}
\author{Samad Ali, Alva Kosasih, Jukka Komulainen, Rajeswari R. P., Oana-Elena Barbu, Keeth Jayasinghe, and Chandy Sankaran}

\maketitle

\begin{abstract}
Joint source-channel coding and modulation (JSCM) has recently emerged as an end-to-end communication technique for transmitting various types of data in semantic communication systems. In this paper, we investigate the use of JSCM for channel state information (CSI) feedback from user equipment (UE) to the network in 6G systems. First, an overview of CSI feedback mechanisms in 5G networks is provided, highlighting their key advantages and limitations. Next, emerging CSI feedback approaches, including autoencoder-based CSI compression techniques, are presented. Although AI-based CSI feedback methods have demonstrated significant potential, they often suffer from severe performance degradation at low signal-to-noise ratios (SNRs), a phenomenon commonly referred to as the cliff effect. JSCM is introduced as a promising solution to address these limitations. Furthermore, the benefits and challenges of JSCM are discussed, and several novel techniques are proposed to overcome its limitations. Simulation results demonstrate the potential of JSCM as an efficient CSI feedback solution for future 6G systems.\end{abstract}


\section{Introduction}\label{S_Intro}
Accurate channel state information (CSI) is essential for converting the large
antenna arrays envisioned for 6G into beamforming and spatial-multiplexing
gains. In a multiple-input multiple-output (MIMO) orthogonal frequency-division
multiplexing (OFDM) system, downlink (DL) CSI characterizes the effective
channel over antenna ports and frequency bands. Measurements of interference and
noise are additionally needed to evaluate a transmission hypothesis and derive
quantities such as the channel quality indicator (CQI). The network (NW) uses
this information to select beams and precoders, determine the transmission
rank, schedule users in time, frequency, and space, and perform link
adaptation. Inaccurate or outdated CSI therefore reduces coverage, spectral
efficiency, and multi-user MIMO performance. The larger arrays, wider
bandwidths, and more diverse deployments considered for 6G make sufficiently
accurate and timely CSI increasingly difficult to acquire.

The NW can acquire
DL-relevant channel knowledge through two principal routes. In time-division
duplex (TDD), the NW may estimate the uplink (UL) channel from sounding
reference signals (SRSs) and exploit propagation-channel reciprocity. This
route requires adequate calibration and antenna-port mapping because the user
equipment (UE) and NW radio-frequency (RF) chains are not reciprocal. 

In frequency-division duplex (FDD), exact instantaneous UL--DL reciprocity is generally unavailable, although longer-term spatial or delay characteristics may still be shared between the links.

The second route uses DL CSI reference signal (CSI-RS) resources. The UE
measures configured channel- and, where applicable, interference-measurement
resources and reports selected CSI quantities \cite{3GPP38214}. Depending on
the configured report quantity, a report may include a CSI-RS resource
indicator (CRI), rank indicator (RI), precoding matrix indicator (PMI), CQI,
and related quantities. RI, PMI, and CQI are recommendations derived under
specified codebook, receiver, and transmission assumptions. 

For perspective, representing one complex channel coefficient using two 32-bit floating-point values already requires 64 bits. Reporting such coefficients for every transmit port, receive port, and frequency sample would be impractical. Therefore, floating-point representation is not a candidate overthe-air format.  NR therefore uses
structured, finite-bit CSI reports transported as uplink control information
(UCI): periodic CSI is carried on the physical uplink control channel (PUCCH),
aperiodic CSI on the physical uplink shared channel (PUSCH), and
semi-persistent CSI on PUCCH or on DCI-activated PUSCH
\cite{3GPP38212, 3GPP38213, 3GPP38214}.

CSI feedback can be classified by the meaning of the reported object. In
\emph{implicit feedback}, the UE recommends transmission-related quantities
under configured assumptions. NR Type-I codebooks generally provide
lower-resolution, lower-overhead PMI and use structured spatial beams with
wideband or subband co-phasing. Type-II codebooks provide higher-resolution
PMI by reporting combinations of multiple spatial beams and their
coefficients; enhanced Type-II additionally applies frequency-domain
compression based on a discrete Fourier transform (DFT). The richer
representation is useful for applications such as
multi-user MIMO but increases feedback overhead and UE processing for basis
selection and coefficient calculation and quantization. The exact UE
implementation is not standardized, but these costs become more significant
as the number of CSI-RS ports, subbands, and candidate basis vectors increases
\cite{3GPP38214,R1_2604971,R1_2605298}.

A configurable or downloadable codebook is one possible 6G evolution. Related
concepts were proposed during LTE-Advanced standardization
\cite{R1_091305,R1_091306}, but they did not become the LTE baseline. In the
current 6G radio study, configurable bases are being evaluated alongside fixed
DFT-based baselines. The NW may derive a channel-matched basis from SRS,
previous CSI reports, or slowly varying channel properties and configure that
basis for the UE. An eigenbasis, for example, may approximate a dominant
channel subspace. Such a design can reduce the UE search space or the
instantaneous report size, but these gains are conditional on the cost and
timeliness of basis transmissions, updates, storage,  and interoperability. These costs must be included in a fair comparison
\cite{R1_2605298,R1_2605388}.

In \emph{explicit feedback}, the UE reports a channel-related object rather
than only a recommended precoder and link-adaptation quantities. Candidate
objects include a compressed channel matrix, a channel subspace, or dominant
singular-vector or eigenvector components. Explicit feedback does not imply
uncompressed feedback. A conventional implementation may transform the
channel into a spatial--frequency or angle--delay basis, retain selected
components, and quantize their coefficients. The reconstructed object can
give the NW greater freedom for multi-user scheduling, precoder design,
prediction, or sensing, but the benefit and report size depend on the chosen
target and accuracy. The implicit--
explicit distinction is therefore defined
by the reported CSI quantities, not by whether a DFT or another transform is used
\cite{3GPP38843,R1_2605298,R1_2605834}. AI-based approaches could also be used to compress the CSI feedback data. In \cite{csi-net}, an autoencoder architecture is used in which an AI encoder compresses the CSI matrix into a latent vector that is then quantized and transmitted to the receiver. An AI decoder at the receiver then reconstructs the CSI data. This method, although powerful, suffers from a sudden drop in performance at low SNR, a phenomenon known as the cliff effect.

Joint source--channel coding and modulation (JSCM) \cite{10747747} is a candidate architecture
for compressing and conveying CSI. Conventionally, the UE
represents and quantizes CSI as bits, applies the applicable UCI channel
coding and rate matching, and maps the coded bits to modulation symbols. JSCM
instead maps the CSI target directly to a lower-dimensional sequence of
complex UL symbols using, for example, a neural encoder or a linear
projection. After UL channel estimation and equalization, a decoder
reconstructs the target CSI. Performance evaluations show that this approach can soften the “cliff effect” that occurs when the UL feedback SNR falls
below the operating threshold of a conventional digital scheme \cite{R1_2604971}.

JSCM-based CSI compression is being evaluated within the 3GPP Release-20
Study on 6G Radio; it is not yet a normative 6G feedback mechanism
\cite{R1_2605388}. The following are key problems and our proposed solutions:

\begin{itemize} 
\item \emph{Interoperability:} A two-sided solution requires compatible UE and NW models, which may be difficult to coordinate across vendors. Our proposed solution to address this issue is to employ a predefined and commonly known projection at the UE, while confining learning to the NW-side decoder. 
\item \emph{UE complexity:} A neural encoder or dense projection can require substantial computation, memory, and parameter-transfer overhead. Therefore, complexity reduction methods should be investigated. We propose Kronecker-structured projections as one potential solution to these problems. 
\item \emph{RF compatibility:} In JSCM, the produced symbols could have arbitrary locations on the constellation diagram. Such JSCM symbols can have unfavorable amplitude statistics and can erode the low peak-to-average power ratio (PAPR) advantage of DFT-spread OFDM (DFT-s-OFDM). To improve RF compatibility, the outputs are constrained to standard QAM points, while tanh-based bounding, average-power-matching regularization, and a KL-divergence penalty encourage approximately uniform constellation utilization. 
\item \emph{Reliability assessment:} JSCM reconstructs an approximate continuous-valued object rather than a decoded source-bit sequence. A conventional cyclic redundancy check (CRC) therefore cannot directly accept or reject the reconstructed CSI. To address this problem, we propose redundancy bits for reliability verification based on robust hashing of continuous data.
\end{itemize}

The remainder of this paper is organized as follows. Section \ref{JSCM} presents JSCM for CSI feedback. Section \ref{jscmforcsifeedback} discusses the main issues related to JSCM-based CSI feedback. Simulation results are provided in Section \ref{results}, and conclusions are drawn in Section \ref{conclusion}.

\section{Joint Source--Channel Coding and Modulation}\label{JSCM}

JSCM replaces the conventional separation of source representation, channel
coding, and modulation with a jointly designed mapping from the source to
channel-input symbols. For CSI feedback, a neural encoder or structured
projection matrix maps target data such as a channel subspace or precoding matrix to a
lower-dimensional complex latent sequence, and a decoder reconstructs the
target from the equalized received symbols
\cite{10747747}. This approach does not contradict the classical
source--channel separation theorem: the practical motivation arises from
finite blocklength, latency and complexity constraints, source or channel
mismatch, and the need to optimize a task-specific distortion measure.

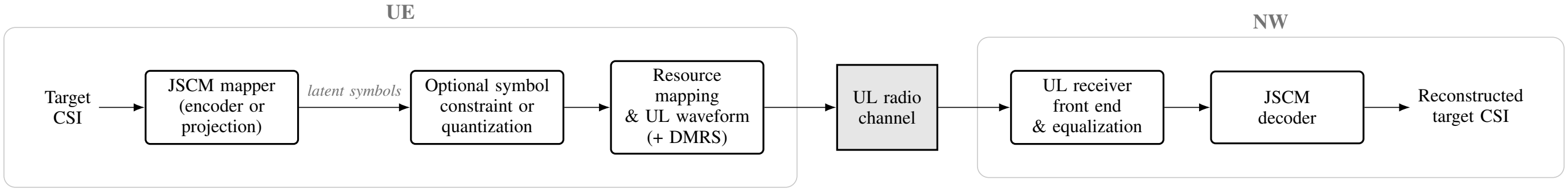
\begin{figure*}[t]
  \centering
  \resizebox{\textwidth}{!}{%
  \begin{tikzpicture}[
      font=\footnotesize, >=Latex, node distance=5mm,
      block/.style={rectangle, rounded corners=2pt, draw, thick, align=center,
                    minimum height=11mm, text width=19mm, fill=white!6},
      io/.style={align=center},
      lbl/.style={midway, above, font=\scriptsize\itshape, text=black!55},
      grp/.style={rounded corners=5pt, inner sep=5mm}
    ]
    \node[io] (src) {Target\\CSI};
    \node[block, right=of src] (senc) {Representation\\\& quantization};
    \node[block, right=of senc] (coding) {CRC, if applicable,\\UCI coding\\\& rate matching};
    \node[block, right=of coding] (qam) {QAM\\mapping};
    \node[block, right=of qam] (wave) {Resource mapping\\\& UL waveform\\(+ DMRS)};
    \node[draw, thick, fill=black!10, align=center, text width=13mm,
          minimum height=13mm, right=9mm of wave] (ch) {UL radio\\channel};
    \node[block, right=9mm of ch] (front) {UL receiver\\front end\\\& equalization};
    \node[block, right=of front] (dec) {Demapping\\\& UCI decoding};
    \node[io, right=of dec] (out) {Decoded\\CSI report};

    \draw[->] (src) -- (senc);
    \draw[->] (senc) -- (coding) node[lbl]{bits};
    \draw[->] (coding) -- (qam);
    \draw[->] (qam) -- (wave);
    \draw[->] (wave) -- (ch);
    \draw[->] (ch) -- (front);
    \draw[->] (front) -- (dec);
    \draw[->] (dec) -- (out);

    \begin{scope}[on background layer]
      \node[grp, fill=white!3, draw=white!45!black!40,
            fit=(src)(wave),
            label={[black!55,font=\small\bfseries]above:UE}] {};
      \node[grp, fill=white!4, draw=white!45!black!40,
            fit=(front)(out),
            label={[black!55,font=\small\bfseries]above:NW}] {};
    \end{scope}
  \end{tikzpicture}}

  \vspace{3mm}
  \makebox[\textwidth]{\footnotesize
  (a) Separated digital CSI feedback with a discrete bit interface.}
  \vspace{3mm}

  \resizebox{\textwidth}{!}{%
  \begin{tikzpicture}[
      font=\footnotesize, >=Latex, node distance=7mm,
      block/.style={rectangle, rounded corners=2pt, draw, thick, align=center,
                    minimum height=11mm, text width=21mm, fill=white!8},
      nn/.style={block, fill=white!16},
      io/.style={align=center},
      lbl/.style={midway, above, font=\scriptsize\itshape, text=black!55},
      grp/.style={rounded corners=5pt, inner sep=5mm}
    ]
    \node[io] (src) {Target\\CSI};
    \node[nn, right=of src] (enc) {JSCM mapper\\(encoder or\\projection)};
    \node[block, right=17mm of enc] (shape) {Optional symbol\\constraint or\\quantization};
    \node[block, right=of shape] (wave) {Resource mapping\\\& UL waveform\\(+ DMRS)};
    \node[draw, thick, fill=black!10, align=center, text width=13mm,
          minimum height=13mm, right=11mm of wave] (ch) {UL radio\\channel};
    \node[block, right=11mm of ch] (front) {UL receiver\\front end\\\& equalization};
    \node[nn, right=of front] (dec) {JSCM\\decoder};
    \node[io, right=of dec] (out) {Reconstructed\\target CSI};

    \draw[->] (src) -- (enc);
    \draw[->] (enc) -- (shape) node[lbl]{latent symbols};
    \draw[->] (shape) -- (wave);
    \draw[->] (wave) -- (ch);
    \draw[->] (ch) -- (front);
    \draw[->] (front) -- (dec);
    \draw[->] (dec) -- (out);

    \begin{scope}[on background layer]
      \node[grp, fill=white!4, draw=white!45!black!40,
            fit=(src)(wave),
            label={[black!55,font=\small\bfseries]above:UE}] {};
      \node[grp, fill=white!4, draw=white!45!black!40,
            fit=(front)(out),
            label={[black!55,font=\small\bfseries]above:NW}] {};
    \end{scope}
  \end{tikzpicture}}

  \vspace{3mm}
  \makebox[\textwidth]{\footnotesize
      (b) JSCM CSI feedback with a latent-symbol interface. }

  \caption{Candidate UL chains for CSI feedback. Both chains retain resource
  mapping, waveform generation, DMRS, and the conventional receiver front
  end. JSCM replaces the discrete CSI-bit and coded-modulation interface with
  a direct symbol-domain mapping and approximate CSI reconstruction.}
  \label{fig:jscm_vs_ofdm}
\end{figure*}

Figure~\ref{fig:jscm_vs_ofdm} contrasts candidate separated and JSCM chains.
In a conventional CSI-feedback chain, the CSI representation is quantized to
bits, protected using the applicable UCI coding and rate-matching procedures,
quadrature amplitude modulation (QAM)-mapped, and transmitted on allocated UL
resources. NR CSI carried as UCI
uses polar or small-block-length coding depending on the payload and
configuration \cite{3GPP38212}. At the receiver, the NW estimates and
equalizes the UL channel, demaps and decodes the UCI, and recovers the
quantized CSI report.

In the candidate JSCM chain, the UE maps the CSI target to latent symbols,
optionally constrains or quantizes those symbols, and inserts them into the UL
resource grid. Cyclic-prefix OFDM (CP-OFDM) or DFT-s-OFDM waveform generation
and demodulation reference signals (DMRS) remain necessary, as do the
corresponding receiver front end, channel estimation, equalization, and, for
DFT-s-OFDM, de-spreading. The learned decoder operates on the resulting
symbol estimates. JSCM therefore replaces the CSI
representation-to-bit and coded-modulation interface; it does not replace the
entire UL physical-layer waveform or receiver.

A principal motivation for JSCM is graceful rather than all-or-nothing
reconstruction as the feedback-link quality changes. Joint optimization can
adapt the latent representation to both the CSI statistics and the modeled UL
channel. The number of transmitted latent symbols can also serve as a rate
control, but changing that number is not automatically transparent: the UE
and NW must use compatible dimensions, resource mappings, and decoder
behavior, for example through dedicated models or mixed-dimension training
\cite{R1_2605388}.

These benefits come at the cost of reduced modularity. A practical design
must specify the CSI target and its ordering, preprocessing and normalization,
latent dimension, symbol scaling, UL resource mapping, model or projection
identifier, activation and update procedure, and fallback behavior. It must
also be evaluated under realistic channel-estimation error, equalization
residuals, RF impairment, and distribution mismatch. End-to-end learning
does not by itself provide interoperability, RF compliance, error detection,
or worst-case performance guarantees.

\section{JSCM Aspects}\label{jscmforcsifeedback}

Within the Release-20 6G radio study, RAN1 has considered JSCM based on a UE
projection matrix or a more general encoder, with an NW-side reconstruction
model. The studied targets include both a precoding matrix and explicit
channel information. The evaluation scope also includes JSCM constellations and
PAPR assumptions, error-detection behavior, scalability, generalization, and
multiplexing with other UCI or the uplink shared channel (UL-SCH)
\cite{R1_2605388}.
These are study assumptions and candidate methods, not yet standardized UE or
NW procedures.
\subsection{UE and NW Model Partitioning}

In a two-sided learned design, a trainable UE encoder maps the target CSI to
low-dimensional complex symbols and a corresponding learned NW decoder
reconstructs the CSI after UL equalization. Because the two functions are
normally optimized jointly, they must remain compatible in architecture or
interface, parameters, preprocessing, normalization, latent dimension,
version, and update timing. A mismatch can cause reconstruction failure even
when the UE and NW models perform well with their intended partners. The UE
encoder can also impose substantial computation, memory, and energy costs.

It is important to clarify what is meant by \emph{one-sided}. In a strict NW-decoder-only design,
the UE applies a fixed deterministic projection that is not jointly optimized with the NW decoder. For instance, the projection can be predefined or generated from a commonly known rule, such as a pseudo-random Gaussian or orthogonal projection generated from a common seed.

Only the nonlinear NW reconstruction model is
learned. This removes a trainable UE model, but the input ordering,
normalization, projection dimensions or seed, and symbol scaling must still
be shared.

In current study discussions, a solution may still be considered NW-sided even if it includes a learned linear projection
at the UE side, as the main AI model, the decoder, is at the NW.
From a deployment perspective, however, a projection jointly learned
with the decoder and then configured to the UE is still an encoder parameter
on the UE side. It must be transferred, stored, identified, and synchronized
with a compatible decoder. We therefore distinguish three cases:
\begin{itemize}
    \item a two-sided nonlinear learned encoder--decoder pair;
    \item a fixed-projection, NW-decoder-only design; and
    \item an NW-trained projection-assisted design in which a learned linear
    projection is deployed at the UE.
\end{itemize}

During development, the NW can emulate the full processing chain, including
CSI preprocessing, the UE mapping, UL channel and RF impairments, receiver
channel estimation and equalization, and the NW decoder. For a fixed
projection, only the decoder is optimized. For an NW-trained
projection-assisted design, the projection and decoder may be jointly
optimized and the resulting projection configured to the UE. Decoder-only
updates are transparent to the UE only if they remain compatible with the
active projection and preprocessing. Any projection update requires an
explicitly synchronized activation procedure and a defined fallback.


\subsection{Kronecker-Structured Projection}

In projection-based JSCM, the complex CSI over configured ports and subbands
is mapped to a smaller set of complex UL symbols. A dense real-valued mapping
grows as the product of the input and output dimensions. For 32 complex CSI
ports, 13 subbands, and 72 complex transmitted symbols, a real representation
has \(2\times32\times13=832\) input values and \(2\times72=144\)
output values. A dense \(144\times832\) projection therefore contains
119,808 real-valued scalar parameters.

A Kronecker-structured projection replaces the dense matrix with two smaller
factors. For example, arrange the CSI as
\(\mathbf{X}\in\mathbb{R}^{13\times64}\) and compute
\begin{equation}
    \mathbf{Z}=\mathbf{A}\mathbf{X}\mathbf{B}^{\mathsf T},
    \qquad
    \mathbf{A}\in\mathbb{R}^{12\times13},\quad
    \mathbf{B}\in\mathbb{R}^{12\times64}.
\end{equation}
The \(12\times12\) output contains 144 real values, which form 72 complex
symbols. Equivalently,
\(\operatorname{vec}(\mathbf{Z})=(\mathbf{B}\otimes\mathbf{A})
\operatorname{vec}(\mathbf{X})\), without constructing the full Kronecker
matrix at the UE.

The two factors contain \(12\times13+12\times64=924\) scalar parameters,
approximately 130 times fewer than the dense projection. The cited design
further reports parameter sharing between the real and imaginary components,
giving 462 independent parameters: 78 associated with \(\mathbf{A}\) and 384
with \(\mathbf{B}\). The precise sharing pattern is a design choice and is
not determined by the dimensions above. If \(\mathbf{B}\) is fixed and only
\(\mathbf{A}\) is learned under the same sharing, 78 independent parameters
remain; four-bit coefficient quantization corresponds to 312 raw parameter
bits, excluding identifiers, framing, error protection, and activation
signaling \cite{R1_2605388}.

The factors may be trained jointly with the NW decoder using a
CSI-reconstruction loss and then fixed for inference. For the cited 32-port,
13-subband, and 72-symbol setup, the fully learnable Kronecker design was
reported with a squared generalized cosine similarity (SGCS) loss of
approximately 0.02
\cite{R1_2604971,R1_2605388}. That result is specific to the evaluated CSI
target, channel distribution, feedback dimension, metric, and comparison
baseline;
it does not establish the same trade-off for every rank, antenna
configuration, or propagation environment. Kronecker structure reduces
storage and transfer overhead and can reduce arithmetic when implemented as
sequential factor transforms, but the computational reduction is
implementation-dependent and is not the same as the approximately 130-fold
parameter reduction.

\subsection{Constellation Constraints and RF Compatibility}
RAN1 has agreed that the CP-OFDM and DFT-s-OFDM waveforms as defined in 5G NR
are supported for the 6G radio uplink, and that enhancements or modifications
to DFT-s-OFDM for the uplink are not precluded as potential additions
\cite{R1_2506595}.  Symbol statistics are especially important for DFT-s-OFDM because its time-domain envelope retains a stronger dependence on the input-symbol amplitudes than CP-OFDM. Digitally generated JSCM baseband symbols need not be confined to a standardized constellation and can therefore erode the low-PAPR advantage normally associated with DFT-s-OFDM. Increased PAPR or cubic metric can require additional maximum-power reduction or power-amplifier back-off and can degrade error-vector magnitude (EVM), adjacent-channel leakage, and CSI reconstruction.

Mapping each JSCM output to its nearest point in a standard QAM constellation
is one way to bound the symbol amplitudes and reuse existing modulation
alphabets \cite{R1_2605320}. It introduces quantization distortion and does
not turn the JSCM payload into conventionally coded bits. Moreover,
nearest-point mapping can produce highly non-uniform constellation occupancy,
with most symbols concentrated near the inner points. Because the DFT-s-OFDM envelope depends on the
input-amplitude distribution, this concentration need not reproduce the PAPR
of scrambled and coded QAM data, and reported results differ. For the encoder, QAM-constrained JSCM symbols
still exhibited higher DFT-s-OFDM PAPR than the corresponding QAM baselines
\cite{R1_2605388}. Another evaluation reported that unconstrained
Gaussian-like JSCM symbols incurred approximately 1.7~dB higher PAPR than
legacy 64-QAM at a complementary cumulative distribution function (CCDF)
level of 0.1\%, whereas 64-QAM-constrained symbols recovered PAPR comparable to
that baseline \cite{R1_2605320}. QAM mapping
therefore bounds the symbol alphabet but does not by itself guarantee
conventional DFT-s-OFDM PAPR across encoder designs and training
configurations.

A second approach restricts the admissible amplitudes while retaining a
discrete alphabet. One reported design forms a ring constellation by keeping
only the points of a 256-QAM constellation whose magnitudes lie between inner
and outer radii defined relative to the maximum magnitude of the base
constellation \cite{R1_2605320}. Narrowing the ring moves the transmitted
symbols toward a constant-modulus distribution and was reported to reduce
DFT-s-OFDM PAPR, at the cost of removing amplitude degrees of freedom and
reducing CSI-reconstruction accuracy.

A third approach incorporates constellation shaping into end-to-end training
\cite{R1_2605388}. A tanh-based scaling first limits the encoder outputs to
the amplitude range of the target QAM constellation. The training objective
then combines CSI-reconstruction loss with an average-power-matching term and
a Kullback--Leibler (KL) divergence term toward a uniform QAM prior. A differentiable
approximation to hard QAM mapping is used during training, while
nearest-point hard mapping is used during inference. The power term controls
the average energy, and the distribution term discourages concentration on a
small subset of constellation points.

These regularizers target symbol statistics; neither uniform occupancy nor
average-power matching directly guarantees low PAPR for every symbol
sequence. The final design must therefore be assessed using waveform-level
PAPR or cubic-metric distributions and, ultimately, a representative
power-amplifier model and RF metrics such as EVM, maximum-power reduction,
adjacent-channel leakage ratio, and spectrum-emission mask
\cite{R1_2605298,R1_2605388}.

This issue extends beyond a PAPR number. Existing conformance requirements
and transmitter implementations are built around known waveform and
constellation assumptions. A learned or otherwise arbitrary symbol
distribution changes the operating statistics against which EVM, emissions,
and maximum-power reduction are specified and tested; standardized bounds or
fixed symbol constraints may therefore be needed for reproducible
multi-vendor conformance \cite{R1_2605298}.

\subsection{Reliability Verification Using Perceptual Hashing}

A conventional digital feedback receiver can use a CRC, when present, to
test whether a decoded bit block is consistent with the transmitted block.
This test does not establish that the UE's original CSI estimate was accurate
or remains current, but it provides a strong integrity check for the digital
payload. JSCM instead reconstructs an approximate continuous-valued CSI
object. There is no source-bit block at the JSCM decoder output to which the
same CRC check can be directly applied.

To solve this problem, we propose generating redundancy bits using the concept of perceptual hashing, also known as robust hashing of continuous signals \cite{perceptual_hashing}. In our proposed method, redundancy/signature bits are generated from the CSI data at the input of the encoder at the transmitter. The UE transmits the signature as a separate conventionally channel-coded and
CRC-protected payload. The NW forms the same invariant representation
from the reconstructed CSI, applies the same hash, and computes the
normalized Hamming distance between the locally generated signature and the
received signature. A threshold, or an accept--uncertain--reject pair of
thresholds, converts this distance into a reliability decision. Upon
rejection or an unavailable signature, the NW may retain previous CSI when
appropriate, request a new report, or fall back to conventional CSI feedback.

Unlike traditional cryptographic hash functions, which can produce substantially different outputs even for small input changes, a channel-focused perceptual hash maps CSI data to stable signatures that remain structurally similar as long as the underlying physical channel state remains approximately the same. Therefore, in the context of CSI feedback, if the feedback mechanism is reliable and the reconstructed CSI is sufficiently similar to the CSI at the encoder input, the Hamming distance between the signature generated at the receiver and the signature transmitted by the UE will be low.

\begin{figure}[t!] 
    \centering
    \includegraphics[width=0.45\textwidth]{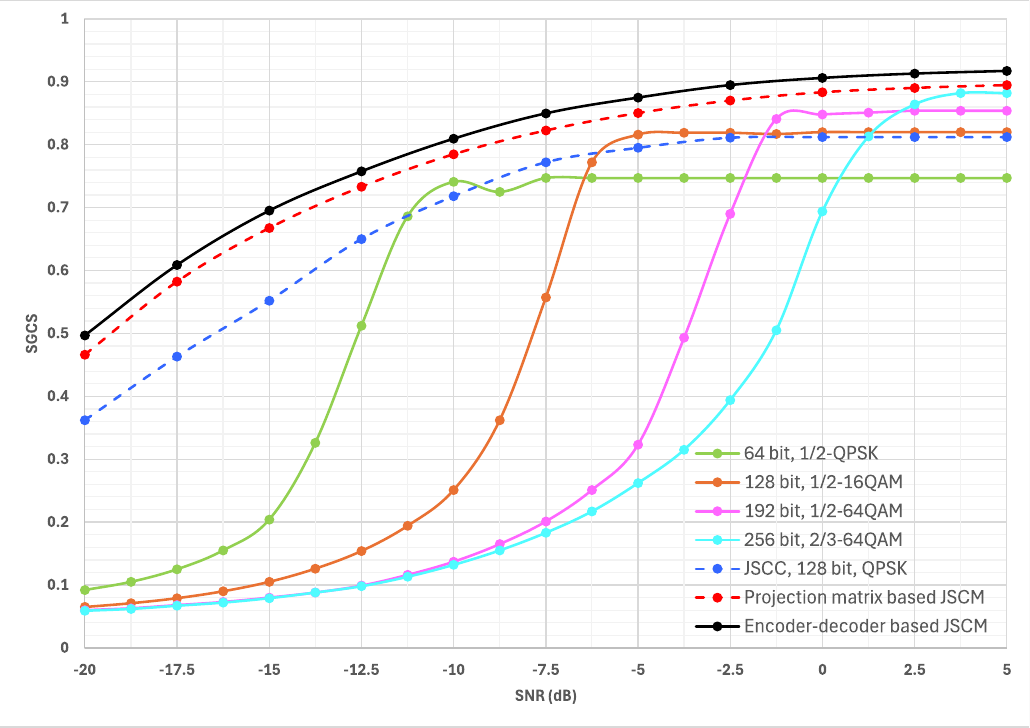} 
    \caption{Performance comparison of JSCM-based CSI feedback with 5GA Autoencoder-based approach.}
    \label{fig:jscm_sscc}
\end{figure}

\begin{figure}[t!] 
    \centering
    \includegraphics[width=0.45\textwidth]{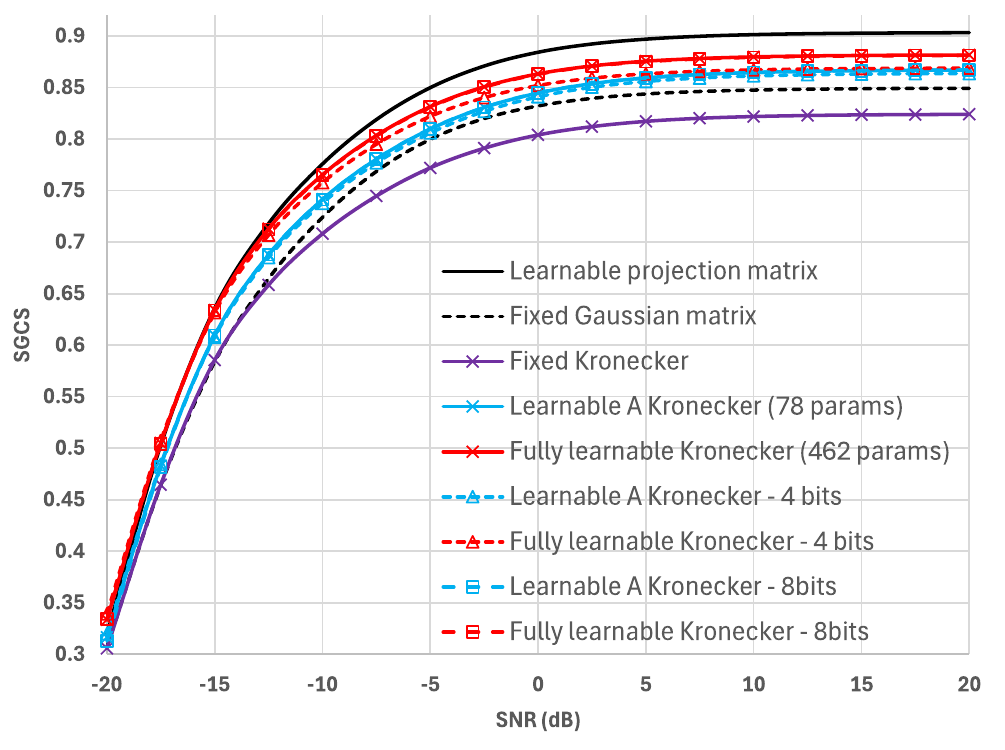} 
    \caption{Performance comparison of different projection-matrix designs.}
    \label{fig:pm_evaluations}
\end{figure}

\section{Simulation Results}\label{results}
The simulation parameters and configurations are described as follows. The dataset consists of rank-1 eigenvectors corresponding to the channel matrices for a UMa channel model. The system configuration comprises 4 RX antennas, 32 TX antennas, 10 MHz bandwidth (13 subbands), and 72 resource elements (REs). The different MCS curves (non JSCC/JSCM) correspond to an offline-trained autoencoder/decoder (similar to Release-19) \cite{csi-net} tested with an NR transmission chain including LDPC coding.. The performance metric is the SGCS between the 13 vectors from the output of the decoder and the corresponding 13 input vectors to the encoder. 

\subsection{Comparison of JSCM with JSCC and 5GA Autoencoder Models}
In Fig. \ref{fig:jscm_sscc} the results show that the learned JSCM schemes alleviate the cliff effect and mainly improve performance in the low-SNR region, especially when SGCS is below 0.6. At medium and high SNR, classical schemes quickly reach higher SGCS and become comparable to, or slightly better than, JSCM. The linear projection matrix based JSCM also performs close to the encoder-decoder based JSCM, indicating that similar gains can be achieved with lower complexity. 

\subsection{Kronecker-Structured Projection}

In Fig. \ref{fig:pm_evaluations}, we evaluate the Kronecker model-based projection matrix at the UE side. Two schemes are considered: 1) a fully learnable model, where both matrices A and B are learned, and 2) a partially learnable model, where matrix A is learned while matrix B is fixed. These schemes are compared against three baselines: a fully learnable linear projection matrix, a fixed Gaussian projection matrix, and a fixed Kronecker-based projection matrix.
For example, with matrix A sized 12 × 13 and matrix B sized (2×72/12) × (2×32), sharing learnable parameters between real and imaginary parts in a complex-valued target CSI reduces the total to 462 parameters. The fully learnable Kronecker model shows only a minor SGCS performance drop of about 0.02 compared to the standard linear projection matrix, which uses 119,808 parameters. When only matrix A is learned and matrix B is derived from an orthogonal matrix, a small performance degradation is observed compared with the fully learnable Kronecker model. Nevertheless, this partially learnable scheme still outperforms the fixed projection matrix baselines, including both the fixed Kronecker-based and Gaussian-based projection matrices. This performance is achieved while reducing the number of learnable projection-matrix parameters by approximately a factor of six compared with the fully learnable Kronecker model.

\begin{figure}[t!] 
    \centering
    \includegraphics[width=0.45\textwidth]{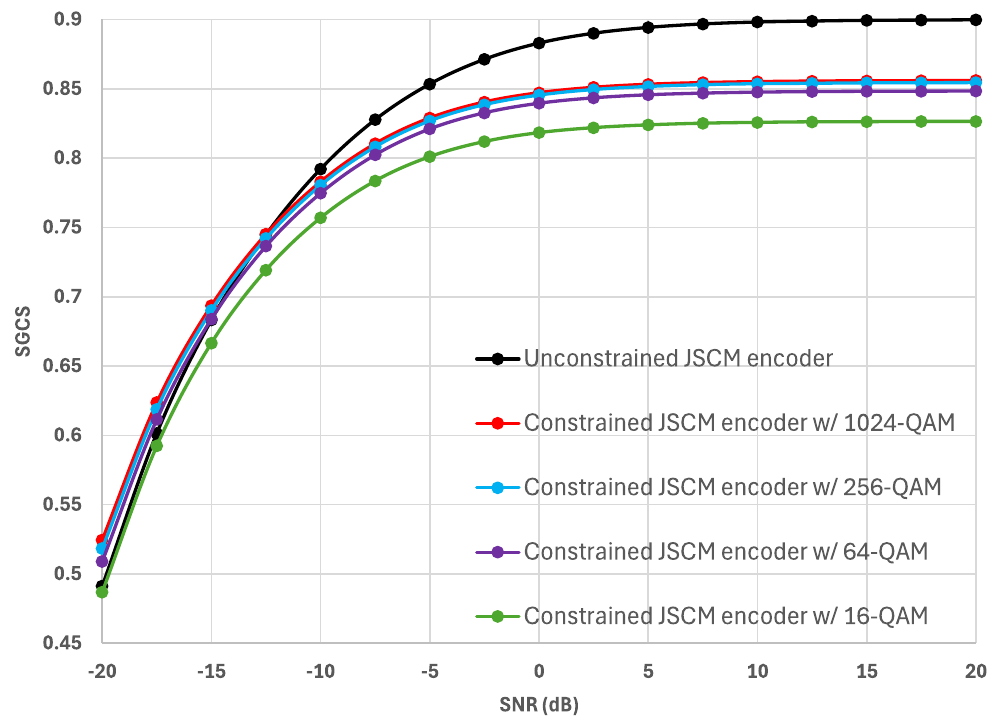} 
    \caption{Performance comparison of constrained and unconstrained JSCM symbols.}
    \label{fig:constrained_unconstrained}
\end{figure}

\begin{figure}[t!]
    \centering
    \includegraphics[width=\columnwidth]{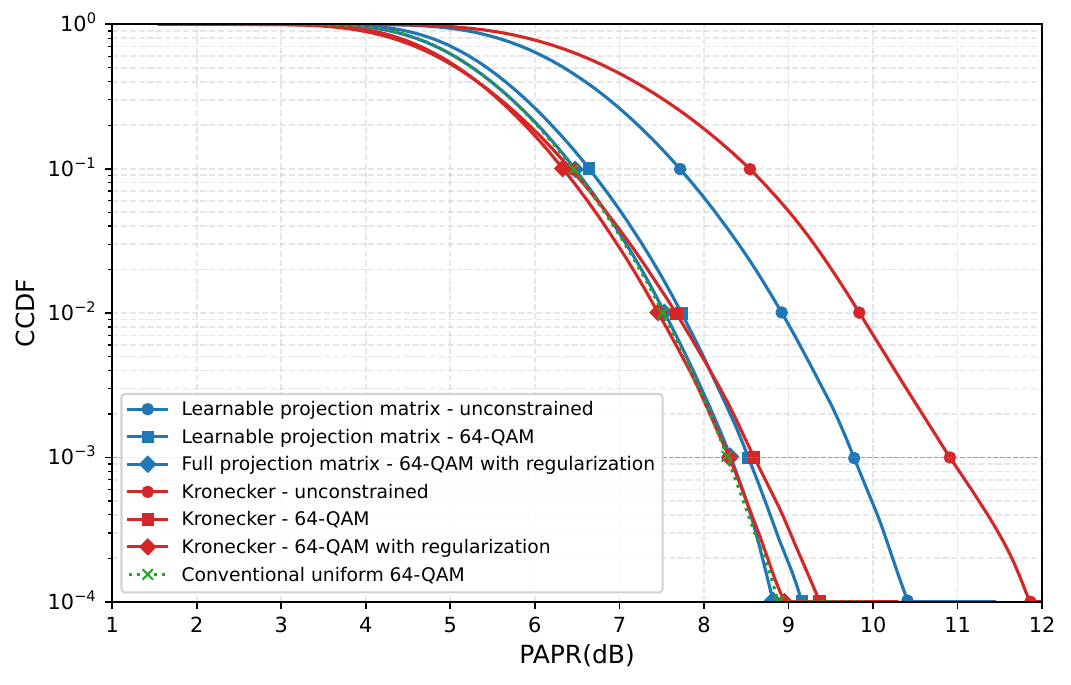}
    \caption{CCDF of DFT-s-OFDM PAPR with and without training-time
    power and distribution regularization.}
    \label{fig:ccdf_papr_dftsofdm}
\end{figure}

\begin{figure*}[t!]
    \centering
    \includegraphics[width=0.9\textwidth]{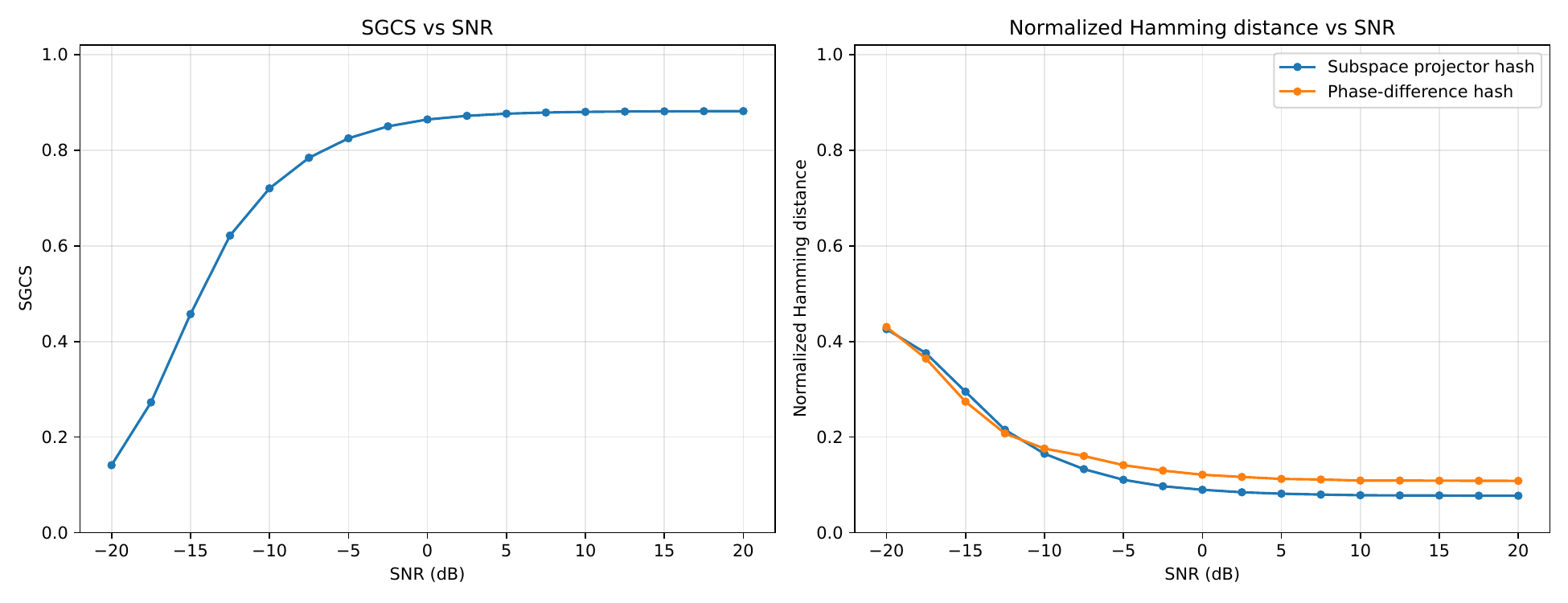}
    \caption{Hybrid robust-hash-based reliability assessment for JSCM. A
    protected signature of an invariant target-CSI representation is compared
    with a signature generated from the corresponding reconstructed-CSI
    representation. The Hamming distance provides a probabilistic,
    task-calibrated reliability metric.}
    \label{fig:perceptual_hashing_result}
\end{figure*}

\subsection{QAM/Standard Constellation Mapping of JSCM Symbols}
In Fig. \ref{fig:constrained_unconstrained}, we show the performance of single-sided JSCM with and without the constraint applied at the encoder side with 16-, 64-, 256-, and 1024-QAM constellation points under the ideal channel scenario. When the constraint is applied, the output of the linear projection matrix is mapped to the considered QAM constellation points using a hard-decision technique, i.e., by minimizing the Euclidean distance between unconstrained JSCM symbols and the QAM constellation points. Therefore, the JSCM symbols are constrained to occupy only the considered QAM constellation points, thus belonging to the same set as the QAM constellation points. This can be viewed as quantization applied to the JSCM symbols. The results show that when 64-QAM is considered, there is an SGCS gap of roughly 0.05 compared to the unconstrained JSCM symbols. Similar performance is achieved when the QAM constellation order is increased to 256 and 1024. Therefore, such QAM constellation schemes may be considered for constraining the JSCM symbols.

\subsection{PAPR Analysis}
 Fig.~\ref{fig:ccdf_papr_dftsofdm} compares the PAPR performance of the JSCM signals obtained using the different approaches discussed in Section III-C. The evaluations are performed using a DFT-s-OFDM waveform, where the PAPR variations among the considered approaches are more pronounced. The symbols generated using a learned projection matrix with unconstrained and unquantized outputs exhibit a 0.1\% CCDF PAPR of 9.75 dB. Employing a Kronecker-structured projection matrix further increases the PAPR by approximately 1.2 dB. Quantizing the projection matrix outputs to 64-QAM reduces the PAPR by about 1.5 dB. Moreover, the use of a Kronecker-structured projection matrix does not significantly degrade the PAPR when 64-QAM quantization is applied. Incorporating KL regularization together with 64-QAM quantization provides an additional PAPR reduction of approximately 0.3 dB, resulting in a PAPR performance comparable to that of conventional uniform 64-QAM signaling.

\subsection{JSCM Reliability Assessment}
Fig. \ref{fig:perceptual_hashing_result} shows the SGCS of the JSCM system for various SNR values, along with the normalized Hamming distance between the transmitted hash bits generated at the encoder and the reconstructed hash bits generated at the receiver. The normalized Hamming distance obtained using the phase-difference hashing method exhibits a strong correlation with the SGCS. This indicates that a mapping can be established between the SGCS and the normalized Hamming distance, enabling the Hamming distance to serve as a reliability metric for JSCM transmissions.

\section{Conclusions}\label{conclusion}
In this paper, JSCM-based CSI feedback for 6G networks has been presented and evaluated. Conventional and AI-based CSI feedback solutions have been reviewed, and their limitations under challenging channel conditions have been highlighted. JSCM has been shown to provide a promising framework for alleviating the cliff effect and enabling graceful CSI reconstruction under degraded feedback-link conditions. In addition, key challenges associated with JSCM have been identified, and potential solutions have been discussed. The presented results demonstrate the potential of JSCM for efficient CSI feedback in future 6G systems.



\bibliographystyle{IEEEtran}
\bibliography{refs}

\end{document}